\documentclass[aip,graphicx,natbib=false]{revtex4-1}

\usepackage{graphicx}
\usepackage{comment}
\usepackage[disable]{todonotes}

\begin{document}

\title{Revealing sample-geometry dependent modes of direct electromagnetic interaction using electron-photon coincidences: \\
Toward resonant excitation of two-level systems by free electrons} %

\author{Alissa Mayoud Freilinger}
\affiliation{Université Paris-Saclay, CNRS, LPS Orsay, 91405 Orsay, France}
\author{Yves Auad}
\affiliation{Université Paris-Saclay, CNRS, LPS Orsay, 91405 Orsay, France}
\author{Florian Castioni}
\affiliation{Université Paris-Saclay, CNRS, LPS Orsay, 91405 Orsay, France}
\author{Jean-Denis Blazit}
\affiliation{Université Paris-Saclay, CNRS, LPS Orsay, 91405 Orsay, France}
\author{Xiaoyan Li}
\affiliation{Université Paris-Saclay, CNRS, LPS Orsay, 91405 Orsay, France}

\author{Gabriel Mayoud}
\affiliation{Independent engineer, 2 rue du pot qui mousse, 92350 Le Plessis-Robinson, France}

\author{Felix Hitzelhamer}
\affiliation{Institute of Physics, University of Graz, Universit{\"a}tsplatz 5, 8010 Graz, Austria}
\author{Ulrich Hohenester}
\affiliation{Institute of Physics, University of Graz, Universit{\"a}tsplatz 5, 8010 Graz, Austria}

\author{Takashi Taniguchi}
\affiliation{Research Center for Materials Nanoarchitectonics, National Institute for Materials Science, 1-1 Namiki, Tsukuba 305-0044, Japan}
\author{Kenji Watanabe}
\affiliation{Research Center for Electronic and Optical Materials, National Institute for Materials Science, 1-1 Namiki, Tsukuba 305-0044, Japan}

\author{Mathieu Kociak}
\affiliation{Université Paris-Saclay, CNRS, LPS Orsay, 91405 Orsay, France}
\author{Luiz H. G. Tizei}
\email[]{luiz.galvao-tizei@universite-paris-saclay.fr}
\affiliation{Université Paris-Saclay, CNRS, LPS Orsay, 91405 Orsay, France}
\affiliation{Bruker AXS LLC, Kirkland, WA, USA}

\date{\today}

\begin{abstract}
Resonant excitation of solid-state two-level systems by free electrons can expand the possibilities of optical experiments with nanometer spatial resolution, but its detection remains an open challenge. We performed cathodoluminescence excitation (CLE) spectroscopy on carbon-doped hexagonal boron nitride (hBN) containing a high density of 4.1 eV defects to investigate these excitations. Our experiments revealed thickness- and acceleration voltage-dependent spectral features within the hBN band gap. Retarded electrodynamic simulations of a fast electron crossing an anisotropic dielectric slab successfully reproduced these features, demonstrating that the dominant effect leading to them was the direct electromagnetic interaction rather than resonant defect excitation. This coherent electromagnetic background can be mistaken for defect signatures and is difficult to suppress via spectral or angular filtering. We determined that time gating is the most promising filtering approach owing to differing temporal dynamics between the quasi-instantaneous electromagnetic interaction and the delayed spontaneous emission of the defects. For the 4.1 eV defect in hBN, an improved coincidence time resolution of roughly 100 ps would retain approximately 90 \% of the resonant defect signal, opening the way for the detection of two-level systems excited by free electrons.
\end{abstract}


\maketitle %

\section{Introduction}

Solid-state two-level systems (TLS), including color centers and quantum dots, are of special technological interest because they can act as single-photon sources for quantum communication and computing. \cite{aharonovichSolidstateSinglephotonEmitters2016, couteauApplicationsSinglePhotons2023}
Their emission properties are linked to the local atomic environment and are modified by samples' nanoscale morphology, e.g., through strain or quantum confinement. \cite{kociakCathodoluminescenceScanningTransmission2017a}
One family of TLS is semiconductor quantum dots, with prominent examples including InAs/GaAs, InGaN/GaN, and lead halide perovskite quantum dots. \cite{senellartHighperformanceSemiconductorQuantumdot2017a, batenSinglePhotonEmission2025, parkRoomTemperatureSinglePhoton2015}
Color centers form another class of TLS . For example, the nitrogen-vacancy (NV) center in diamond exhibits long spin coherence times and optically addressable spin states.~\cite{dohertyNitrogenvacancyColourCentre2013} In hexagonal boron nitride (hBN), several defects behave as single-photon emitters \cite{tranQuantumEmissionHexagonal2016, voglDefectsHexagonalBoron2026a, maiQuantumEmittersHexagonal2026}, such as the bright 4.1 eV defect in the UV. \cite{bourrellierBrightUVSingle2016a}

Resonant excitation of TLS with photons is well established \cite{tranResonantExcitationQuantum2017, lvExcitonacousticPhononCoupling2021}. In principle, the same transitions can be driven by free electrons. In practice, resonant excitation of TLS with electrons remains an open challenge.\cite{garciadeabajoOpticalExcitationsElectron2021, garciadeabajoRoadmapQuantumNanophotonics2025} Its demonstration will expand the possible optical experiments with nanometer spatial resolution. \cite{tizeiSpatiallyResolvedQuantum2013b}

Scanning transmission electron microscopy (STEM) combined with cathodoluminescence (CL) is well suited for studying the links between chemical, structural, and emission properties at the nanoscale.~\cite{zhangInGaNNanowiresHigh2016} Fast electrons provide both high spatial resolution and access to a broad excitation energy range, measurable via electron energy-loss spectroscopy (EELS), and the subsequent light emission from the sample can be measured via CL. However, the electron beam is well known to excite a wide variety of processes, from core losses and plasmons to near-band-edge transitions.~\cite{egertonElectronEnergyLossSpectroscopy2011b, garciadeabajoOpticalExcitationsElectron2010} Therefore, via conventional, time-averaged EELS and CL, the excitation process at the origin of a given photon emission cannot be identified.~\cite{coenen2017Cathodoluminescence21stCentury, varkentinaCathodoluminescenceExcitationSpectroscopy2022a}

Cathodoluminescence excitation spectroscopy (CLE)\cite{varkentinaCathodoluminescenceExcitationSpectroscopy2022a, varkentinaExcitationLifetimeExtracted2023}, which is part of a broader family of electron-photon coincidence techniques ~\cite{feistCavitymediatedElectronphotonPairs2022,
yanagimotoTimecorrelatedElectronPhoton2023a, preimesbergerExploringSinglePhotonRecoil2025a, tizeiCathodoluminescenceLightInjection2025} removes this ambiguity by correlating individual energy-loss and photon-detection events. This makes it a good candidate for enabling the detection of resonant excitation of TLS in materials by free electrons.

Electrons can excite electromagnetic modes that preserve a well-defined phase relation with the driving electron field. These processes, referred to as coherent CL, are described within classical electrodynamics. The electron field can create transition radiation (TR)~\cite{ginzburgRadiationUniformlyMoving1996} 
and Cherenkov radiation (CR)~\cite{frankCoherentVisibleRadiation1937}, or excite modes of the structure, such as plasmons, polaritons, or guided modes, which radiate upon decay or scattering.~\cite{garciadeabajoOpticalExcitationsElectron2010, polmanElectronbeamSpectroscopyNanophotonics2019b} 
Electrons also can generate electronic excitations, such as electron–hole pairs, core-hole excitations or excitons. 
Their relaxation can lead to photon emission via radiative recombination processes bearing no fixed phase relation to the electron field. This incoherent CL resembles non-resonant photoluminescence.~\cite{yamamotoCathodoluminescenceSurfacePlasmon2012, zagonelNanometerScaleSpectral2011, garciadeabajoOpticalExcitationsElectron2010, brennyQuantifyingCoherentIncoherent2014}
Resonant excitation of TLS deserves special consideration. It is an electronic excitation that can be regarded as coherent. \cite{garciadeabajoOpticalExcitationsElectron2010} Here, coherence refers to the fact that the induced dipolar response remains phase-related to the driving electron field. The subsequent spontaneous emission is not phase-locked to the electron excitation.

In this letter, we perform CLE on carbon-doped hBN featuring a high density of 4.1 eV defects.~\cite{taniguchiSynthesisHighpurityBoron2007, onoderaCarbonAnnealedHPHThexagonal2020}
This system is of interest because the 4.1 eV emitter is a promising single-photon emitter. Moreover hBN flakes have atomically flat steps of well-defined thickness, a convenient model system for comparison with electrodynamic calculations. We focus on the energy region in the band gap, where one expects two classes of excitations: the excitation of electromagnetic modes of the structure and the resonant excitation of defect centers. We observe spectral features that depend on sample thickness and acceleration voltage. Simulations of the direct electromagnetic interaction of a dielectric slab with fast electrons reproduce these features, which we attribute to these electromagnetic phenomena rather than to defect excitation. This signal falls in the energy range where resonant defect excitation is expected, appearing as a background. So we discuss how it can be suppressed.

\section{Methods}

\begin{figure}[ht]
    \centering
    \includegraphics[width=0.9\linewidth]{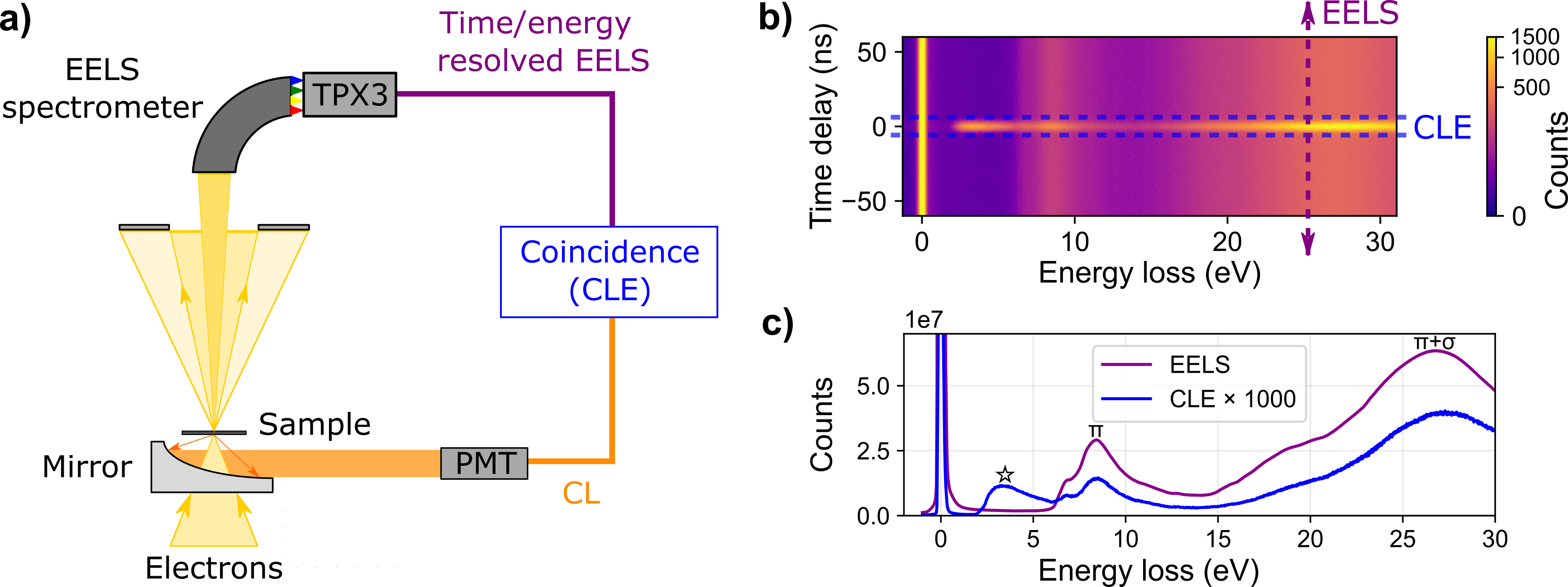}
    \caption{a) Experimental setup for cathodoluminescence excitation spectroscopy (CLE): In a STEM, a fast electron beam is scanned across the sample; images can be formed by detecting elastically scattered electrons e.g., on an annular dark-field detector; the energy lost by inelastically scattered electrons is detected by an EELS spectrometer using an event-based detector (Timepix3, abbreviated TPX3 in the figure). CL emission is collected via a parabolic mirror sent via lenses and optical fibers to a PMT.  EELS and CL signals are timestamped. b) Time-energy histogram showing the temporal separation of electron-photon pairs as a function of energy loss. c) EELS and CLE spectra of hBN.
    }
    \label{fig:1_cle}
\end{figure}

CLE has been described in detail in Ref. \cite{varkentinaCathodoluminescenceExcitationSpectroscopy2022a} and is schematically explained in Fig. \ref{fig:1_cle}(a). A fast electron interaction with a sample can lead to electron energy-losses, measured with EELS, and lead to photon emission, measured with CL. CLE is a coincidence technique that combines the detection of one EELS electron and one CL photon, resulting in EELS spectra filtered by temporal correlation with photon emission.

We used hBN bulk crystals synthesized by the high-temperature and high-pressure method \cite{taniguchiSynthesisHighpurityBoron2007} and subsequently annealed at 2373 K in a nitrogen atmosphere together with a carbon susceptor.~\cite{onoderaCarbonAnnealedHPHThexagonal2020} Bulk crystals were sonicated in isopropanol to obtain flakes. The resulting suspension was drop-cast onto copper TEM grids with a lacey carbon film.

Experiments were performed using a Nion HERMES STEM. The sample was cooled with liquid nitrogen to approximately 100 K in a single-tilt cryo holder. The setup is schematically shown in Fig. \ref{fig:1_cle}(a). EEL spectra were acquired via a Nion IRIS spectrometer and an event-based direct electron detector (CheeTah Timepix3 from ASI). \cite{poikelaTimepix365KChannel2014, auad2024TimeCalibrationStudies} CL was collected via an Attolight M{\"o}nch parabolic mirror and coupled via lenses and a %
fiber with diameter 600~\textmu m optimized for the optical and UV either to a Princeton Instruments optical spectrometer equipped with a ProEM EMCCD camera with 1600x200 pixels for spectrally resolved CL; or to a Hamamatsu H10682-113 photomultiplier tube (PMT) coupled to the timepix for coincidence detection for CLE. The CL spectral detection range covers the whole range of the PMT or it can be limited by optical filters. The data shown were acquired without filter.

CLE data were extracted by filtering EELS events for temporal coincidence with CL events, within a coincidence window of $\pm 7$~ns around the maximum of the delay histogram.
The raw Timepix3 data were decoded and the electron-photon coincidences were found with the software Tp3\_tools~\cite{auadEventbasedHyperspectralEELS2022, auadTimeSTEMTp3toolsRelease2022}.
The time and energy calibrations of the detector~\cite{auad2024TimeCalibrationStudies} were applied with custom Python code, and the resulting spectra and maps were analysed with custom code based on HyperSpy~\cite{francisco_de_la_pena_2026_18379337}.
EELS spectra are obtained from all detected electrons, without selection on coincidence. The resulting CLE and EELS spectra on hBN (Fig. \ref{fig:1_cle}(c)), exhibit hBN well-known features: the pi-plasmon and sigma-plasmon and optical onset.\cite{tarrio1989InterbandTransitionsPlasmons, fossard2017AngleresolvedElectronEnergy} Another feature, marked with a star, is observed below the optical onset. The same feature was observed in Ref. \onlinecite{varkentinaCathodoluminescenceExcitationSpectroscopy2022a}, but not systematically studied.

Multiple CLE-EELS datasets were acquired in the same free-standing region of a sample (approximately $1\times2~\mu\mathrm{m}^2$), which contains steps of different thicknesses. Experimental parameters were also varied: acceleration voltage (60 kV, 100 kV, 200 kV); CL emission filtered or unfiltered; different EELS collection angles; different EELS dispersions. To observe the full spectral shape of the excitations in the band gap only the datasets taken without CL filtering and with a high enough EELS dispersion are suitable. These data are shown in Fig. \ref{fig:2_results}(a), with the spectra extracted at regions of different thicknesses. They were acquired with a semi-convergence angle of 30~mrad, an EELS semi-collection angle of 44~mrad and beam currents between 0.5 and 5~pA, with acquisition times between 15~min and 1~h per dataset.

For thickness estimation, we acquired an additional EELS map at 60 kV with low beam current and short dwell time to avoid saturating the zero-loss peak (ZLP). 
Thickness maps (Fig. 2(b)) were estimated via the $t/\lambda$ method \cite{egertonElectronEnergyLoss2009} with an inelastic mean free path of 58 nm for 60 keV electrons in hBN, as calculated by Shinotsuka et al.~\cite{shinotsukaCalculationsElectronInelastic2018} A CL hyperspectral map was recorded in the same area where CLE maps were taken (see the supplementary material, figure \ref{fig:SI_CLmap}).

We calculated the corresponding electron energy-loss and its radiative part (CLE) using the analytical framework for a fast electron crossing a laterally infinite, anisotropic slab at normal incidence, developed by Govyadinov et al.~\cite{govyadinovProbingLowenergyHyperbolic2017a} which obtains the loss probability from the work done by the electron against the field it induces in the slab (Fig. \ref{fig:2_results}(c)). 

The original framework was developed for infrared phonon polaritons (at $\sim$0.1--0.2~eV) for which retardation is negligible.~\cite{govyadinovProbingLowenergyHyperbolic2017a, konecnaRevealingNanoscaleConfinement2021}
In the 2–6 eV range, retardation can no longer be neglected. We used the fully retarded version of the theory given in the supplementary material of Ref \cite{govyadinovProbingLowenergyHyperbolic2017a}. Since it gives the field ansatz, the boundary conditions, and the loss probabilities, but not the coefficients of the induced field, we solved the resulting linear boundary-value problems and validated the solutions against analytical limits: the Cherenkov threshold condition, recovered in the thick-slab limit~\cite{frankCoherentVisibleRadiation1937, garciadeabajo2004BoundaryEffectsCherenkovb}, and the vanishing of the total loss probability for vanishing thickness \cite{ritchiePlasmaLossesFast1957,  kroegerBerechnungEnergieverlusteSchneller1968}.

The original framework calculates only electron energy-loss, not light emission. To isolate the radiative part, we retained only contributions with in-plane wave vector $q<\omega/c$, which couple to propagating far-field radiation.~\cite{garciadeabajoOpticalExcitationsElectron2010, polmanElectronbeamSpectroscopyNanophotonics2019b} The model identifies the loss inside the light cone ($q<\omega/c$) with emitted light, i.e.\ it does not subtract light that is re-absorbed in the slab before escaping; this is a good approximation in the band gap, where $\mathrm{Im}\,\varepsilon_\perp$ remains below 0.6 up to 5.5~eV, but becomes poorer towards the absorption edge at $\sim$6~eV. Matching our light-collection geometry, we retained only emission into the backward hemisphere, i.e. toward the side from which the electrons arrive. For simplification, the entire backward hemisphere is counted rather than the finite acceptance of the parabolic mirror and this split into backward and forward emission is applied to the entire radiative loss, including the bulk and boundary contributions.
Furthermore, the theory assumes a laterally infinite and free-standing slab, and thus does not take into account light guided in the flake and scattered out at steps or edges or the influence of a substrate.

Because the dielectric response of hBN differs strongly between the in-plane directions and the c axis, we employed the anisotropic version of the theory, and took separate dielectric functions for the two directions from published deep-UV ellipsometry measurements of hBN by Choi et al.~\cite{choiNaturalHyperbolicityHexagonal2026} The electron beam was modeled at 60, 100, and 200 keV, using standard relativistic electron kinematics.

The simulated spectra were multiplied by the wavelength-dependent spectral response of the detection path to account for the transmission of the optical components and the detector sensitivity. These components include two fused silica uncoated UV lenses (Thorlabs  number LA4936  and Edmund Optics number 8919)%
, a Ceramoptec Optran UVNSS 600~$\mu$m fiber %
, and a Hamamatsu H10682-113 PMT (see figure \ref{fig:SI_response} in the supplementary material). %

\section{Results}

\begin{figure}[ht]
    \centering
    \includegraphics[width=1.0\linewidth]{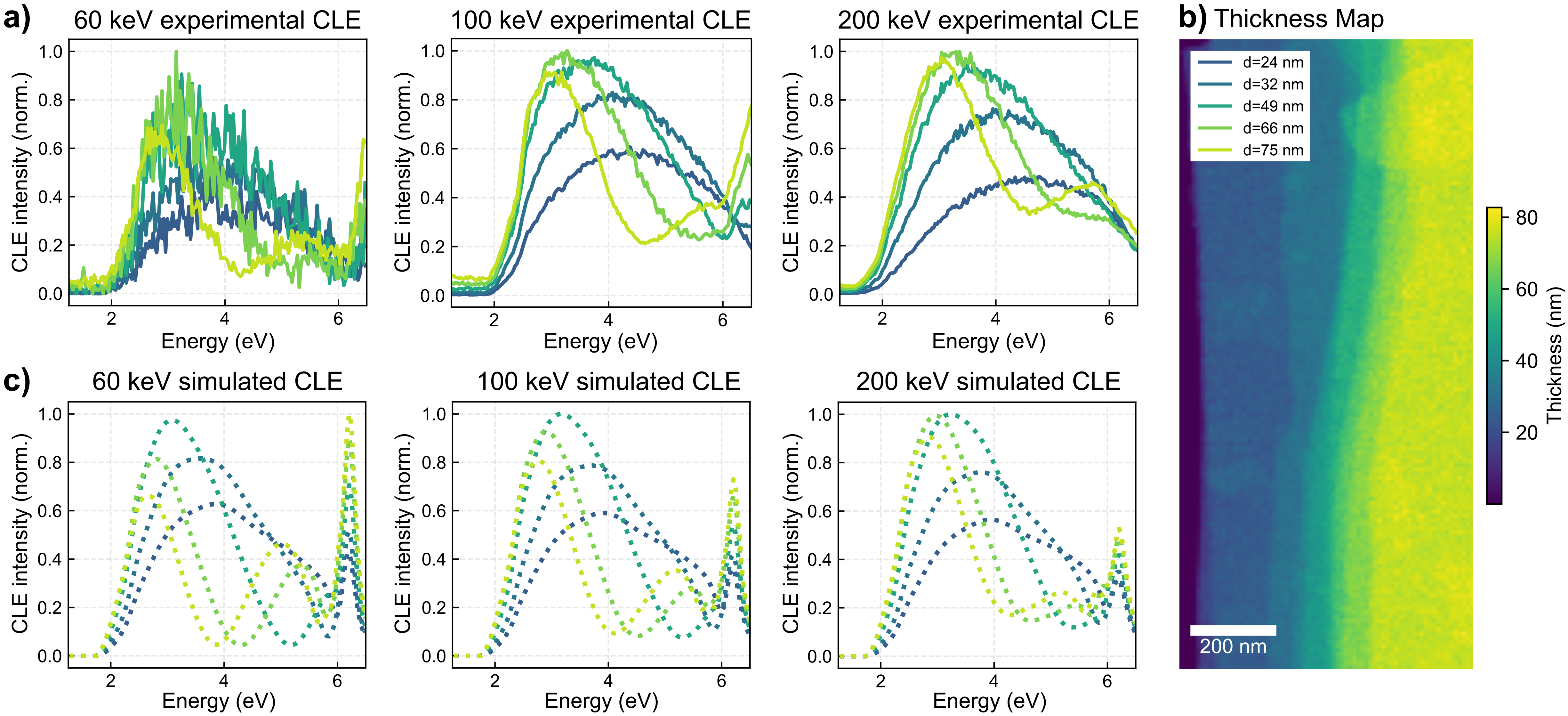}
    \caption{a) CLE spectra averaged over regions of different thicknesses for three acceleration voltages. b) Sample thickness map. c) Simulated CLE spectra for the acceleration voltages and thicknesses matching the experimental data, with correction for the spectral response of the light collection and detection setup.} 
    \label{fig:2_results}
\end{figure}

Fig. \ref{fig:2_results}(a) shows experimental CLE spectra from regions of different thicknesses at different acceleration voltages. We focus on the signal in the band gap, below 6 eV. \cite{cassaboisHexagonalBoronNitride2016, blaseQuasiparticleBandStructure1995} This is the energy range where the 4.1 eV defect shows emission and absorption, where its CLE signal is expected. In the same energy range direct electromagnetic interaction can also lead to CLE, as previously discussed \cite{varkentinaCathodoluminescenceExcitationSpectroscopy2022a} but not quantitatively analyzed. Here, we made quantitative calculations of the direct electromagnetic interaction to attempt to distinguish the two signals.

For this interaction at all acceleration voltages, the thinnest regions show a single broad peak. As sample thickness increases, the peak center shifts to lower energies; for the thickest regions, a second peak appears at approximately 5.5 eV. Simulations of the radiative part of the electron energy-loss are shown in Fig. \ref{fig:2_results}(c). 

The experimentally observed shift of the peak and appearance of a second peak with increasing thickness are well reproduced by the simulation, with energy values in reasonable agreement between experimental data and simulation.

The simulation includes only the direct electromagnetic interaction of the fast electrons with the sample and no electronic excitations or recombination at defects.

The effect of changing the voltage is subtle. With increasing voltage both experimental data and simulations show a broadening and shift of the first peak to slightly higher energies; for the second peak, the simulations show a shift to slightly lower energies, but comparison with the experimental data is more difficult because the second peak is visible only on the thickest steps and is situated near the band gap. There is a subtle variation of the peak intensity ratio between the different thickness steps, which is also remarkably well reproduced by the simulation. 
The experimental data at 60 kV are visibly noisier. This is partly due to the direct electromagnetic interaction probability decreasing with smaller electron speed, and partly simply due to the smaller size of the 60 kV dataset.

\section{Discussion}

By performing CLE on carbon-doped hBN containing 4.1 eV defects, we observe thickness- and voltage-dependent features within the band gap. They are reproduced by simulations of the radiative part of the electron energy-loss caused by the direct electromagnetic interaction of the dielectric slab, based on Ref. \cite{govyadinovProbingLowenergyHyperbolic2017a}. Similar thickness- and voltage-dependent peaks have been reported in CL emission spectra of thin films of mica and silicon~\cite{yamamotoCherenkovTransitionRadiation1996b}, and for silicon and
GaAs~\cite{stoger-pollach2019FundamentalsCathodoluminescenceSTEM}
where they were attributed to interference of TR from top and bottom interface and CR. \cite{yamamotoCherenkovTransitionRadiation1996b, stoger-pollach2019FundamentalsCathodoluminescenceSTEM} Whereas those studies observed the effect in the emitted light, we observe the same modes in the CLE spectrum. In EELS, thickness-dependent features caused by retardation losses have been reported for thin films of Si and GaAs.\cite{erniImpactSurfaceRetardation2008}
In another study, TR has also been detected in coincidence with the electrons that emitted it, with momentum resolution, for a single 100 nm silicon membrane at 200 keV.~\cite{preimesbergerExploringSinglePhotonRecoil2025a}

To model our experiment we rely on simulations of EELS based on the analytical framework of Govyadinov et al. \cite{govyadinovProbingLowenergyHyperbolic2017a}, which intrinsically includes the anisotropy of hBN, and which we adapt to model CLE as the radiative part of EELS. Simulations we performed with the simpler framework of Yamamoto et al. \cite{yamamotoCherenkovTransitionRadiation1996b}, which models CL instead of CLE and does not take into account anisotropy, match our experimental data equally well (see figure \ref{fig:SI_Yamamoto} in the supplementary material).
That a simulation of CL gives the same result as a simulation of CLE is expected for the direct electromagnetic interaction, in which electron energy loss directly leads to photon emission at the same energy.\cite{stoger-pollach2017TransitionRadiationEELSa} Concerning the anisotropy of hBN, we conclude that it has little influence in our case.

The same energy range as the detected direct electromagnetic interaction contains another signal, which we are ultimately interested in: the resonant excitation by fast electrons of color centers in a material, or, more generally, TLS in materials.
Its detection has so far been prevented by its low relative intensity compared to the direct electromagnetic interaction, which additionally, as exemplified in this letter, can produce peak-like features in CLE, which one should take care not to mistake for defect excitations.\cite{fiedlerDisentanglingCathodoluminescenceSpectra2022} 

The physical phenomena taking part in the direct electromagnetic interaction differ in multiple physical properties from defect excitation. Thus, multiple approaches can be envisioned for filtering out contributions to enable the detection of resonant defect excitation and emission in the future. 

Spectral filtering is not possible in most cases because the energy range where resonant excitations of defect centers occur in most semiconductors overlaps with the direct electromagnetic interaction of fast electrons with the sample. \cite{aharonovichSolidstateSinglephotonEmitters2016, garciadeabajoOpticalExcitationsElectron2010, yamamoto_toda_imaging_1995}

\begin{figure}[h!]
    \centering
    \includegraphics[width=0.9\linewidth]{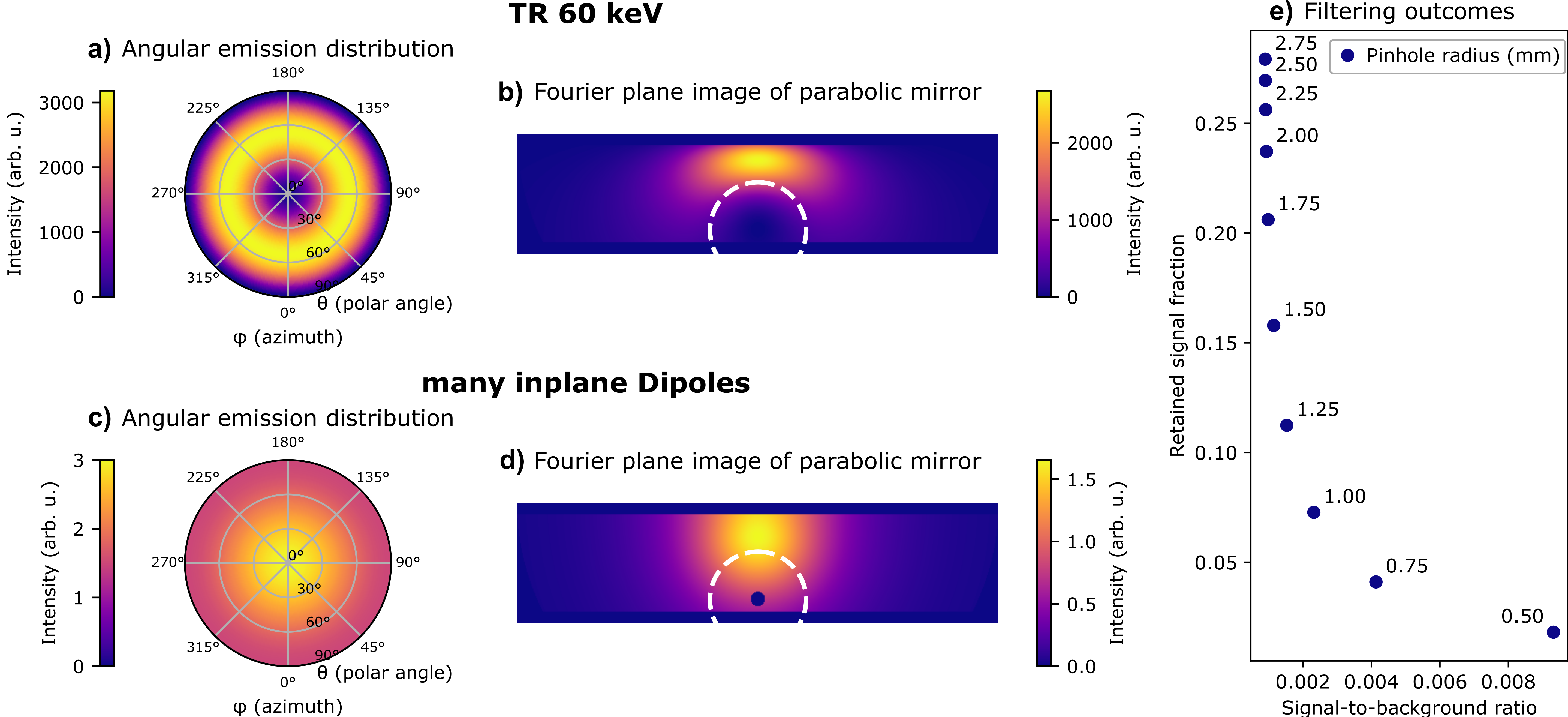}
    \caption{Estimation of efficiency of emission angle filtering due to parabolic mirror distortions following the paraboloid-mirror Fourier-plane treatment of  Ref. \cite{coenen2011AngleresolvedCathodoluminescenceSpectroscopya}: a and c) Emission angular distribution of TR and multiple dipoles oriented in the sample plane perpendicular to the e-beam direction, respectively. b and d) Image of this angular distribution in the Fourier plane of the mirror where angular filtering can take place, with an exemplary pinhole for filtering as dashed circle. Despite the emission angular distribution of c) having the maximum where a) has its minimum, in the mirror Fourier plane the highest intensity regions strongly overlap. e) Attainable retained signal fraction of a signal from many in-plane dipoles in a TR background 1000 times more intense than the defect signal, for different SNR values, depending on pinhole radius. The increases in signal-to-background ratio come  at the cost of losing signal intensity, a pinhole with a radius of 0.5 mm increases the signal-to-background ratio by a factor of 10 compared with the whole mirror, but retains only 1.8 \% of the emitted defect signal instead of 31 \%}
    \label{fig:3_angular_filtering}
\end{figure}

Another distinguishing feature of the phenomena is the angular distribution of their CL emission, as exemplified in Fig. \ref{fig:3_angular_filtering}(a) and (c) for TR and for randomly oriented in-plane dipoles representing hBN defects. \cite{coenen2011AngleresolvedCathodoluminescenceSpectroscopya, brennyQuantifyingCoherentIncoherent2014} However, the millimeter-sized parabolic mirror we use for CL collection distorts the emission patterns so that, in its Fourier plane, the brightest regions of both contributions overlap, as shown in \ref{fig:3_angular_filtering}(b) and (d). Therefore, in our setup, angular filtering is inefficient even for very different angular distributions (see Fig. \ref{fig:3_angular_filtering}(e)). 

Polarization filtering is a further possibility,\cite{coenenPolarizationsensitiveCathodoluminescenceFourier2012, osorioAngleResolvedCathodoluminescenceImaging2016} since at normal incidence, the emission of a slab is p-polarized by symmetry,\cite{garciadeabajoOpticalExcitationsElectron2010, yamamotoCherenkovTransitionRadiation1996b} whereas color centers in hBN emit through strongly linearly polarized in-plane dipoles.~\cite{tranQuantumEmissionHexagonal2016, jungwirthOpticalAbsorptionEmission2017}
However, polarization filtering leads to a loss of a significant part of the intensity and must be combined with angular filtering because the parabolic mirror mixes polarization. \cite{coenenPolarizationsensitiveCathodoluminescenceFourier2012}
Angular selection on the EELS side is a further option, since different excitations have different momentum-transfer dependencies. Cherenkov losses, for instance, are confined to very small scattering angles, which has been exploited to suppress them in band gap measurements by off-axis or large-angle EELS detection. \cite{stoger-pollach2006CerenkovLossesLimit, stoger-pollachInfluenceRelativisticEnergy2007, erniImpactSurfaceRetardation2008} However, the required momentum resolution is difficult to obtain and demands a low convergence angle, which is in conflict with the high resolution requirements for the long-term goal of studying single defect emitters at the nanoscale. \cite{egertonLimitsSpatialEnergy2007, egertonElectronEnergyLoss2009, elgvinAdvancesMomentumresolvedEELS2026}

A fundamental difference between the direct electromagnetic interaction and electronic excitation and emission at defects is their temporal dynamics. While the former in most cases leads to quasi-instantaneous emission \cite{garciadeabajoOpticalExcitationsElectron2010}, for electronic excitations light is emitted only at the decay of these excitations \cite{kociakCathodoluminescenceScanningTransmission2017a, bourrellierBrightUVSingle2016a}, which have lifetimes typically greater than a few hundred ps, and the 4.1 eV defect in hBN specifically has a lifetime of ca. 1 ns. \cite{museur2008DefectrelatedPhotoluminescenceHexagonal, meuret2015PhotonBunchingCathodoluminescencea, varkentinaExcitationLifetimeExtracted2023} 
Temporal discrimination of coherent and incoherent CL has been demonstrated using photon–photon correlations, where coherent CL produces a strong zero-delay bunching peak. \cite{scheucherDiscriminationCoherentIncoherent2022a}
Such a photon-photon correlation approach distinguishes the two contributions by their statistics but carries no information on the excitation. CLE instead correlates the energy-loss with the photon resulting from it, so that a resonant defect excitation would appear directly in the coincidence-filtered loss spectrum.
We therefore consider an improved time resolution of the coincidence detection the most promising way to separate the two signals.

\begin{figure}[h!]
    \centering
    \includegraphics[width=0.9\linewidth]{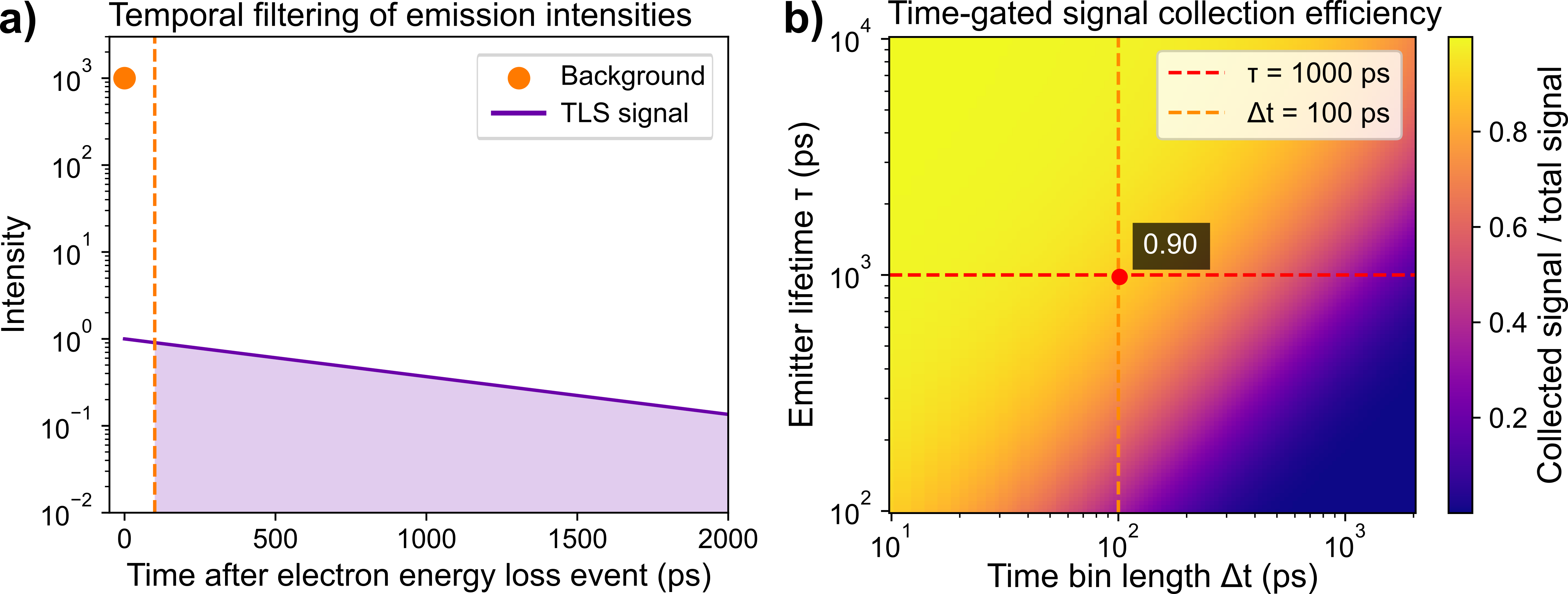}
    \caption{Temporal filtering of a signal with a certain decay time from a quasi-immediately emitted background: a) Time-gating allows discarding all events within a certain time window and thus the instantaneously emitted background, while keeping part of the signal from emitters with finite lifetime. b) Attainable time-gated retained signal fraction when discarding the time bin containing the quasi immediate emission, depending on the decay time of the signal and the time resolution of the detection. The time-gated retained signal fraction approaches unity with increasing time resolution and with increasing decay time. For a signal with decay time 1 ns corresponding to the estimated lifetime of the 4.1 eV defect in hBN and with a time resolution of 100 ps the retained signal fraction would be 0.9}
    \label{fig:4_temporal_filtering}
\end{figure}

With increasing time resolution, it should become possible to discard coincidence events at very small time delays stemming from the direct electromagnetic interaction, while discarding the smallest possible amount of coincidences stemming from resonant defect excitation. 
Fig. \ref{fig:4_temporal_filtering}(a) illustrates time gating for defect emitters as signal and direct electromagnetic interaction as background, for a background three orders of magnitude more intense than the signal.
Fig. \ref{fig:4_temporal_filtering}(b) shows the attainable retained signal fraction after temporal filtering by discarding the time bin containing the instantaneous emission due to the direct electromagnetic interaction, which also removes part of the defect signal.
The plot shows the resulting retained signal fraction for different combinations of defect excitation lifetime and time bin length. For a signal with decay time 1 ns corresponding to the estimated lifetime of the 4.1 eV defect in hBN retaining 90 percent of the signal requires a time resolution of 100 ps.
Our current time resolution of 1.5 ns \cite{auadEventbasedHyperspectralEELS2022, auad2024TimeCalibrationStudies} would already allow for filtering by time gating for signals with longer decay times. NV centers in diamond have lifetimes of tens of nanoseconds.\cite{meuret2015PhotonBunchingCathodoluminescencea, varkentinaExcitationLifetimeExtracted2023} With CLE on diamond nanoparticles containing NV$^0$ centers, the quasi-instantaneous TR and the delayed NV$^0$ emission were already separated in time.\cite{varkentinaExcitationLifetimeExtracted2023} However, the delayed NV$^0$ emission was observed only for energy losses above the band gap of diamond, while for energy losses between 2 and 5~eV, where the resonant excitation of NV$^0$ centers is expected, only the fast decay of TR was found. So far, we were thus unable to detect the resonant excitation of NV centers.

In summary, CLE on carbon-doped hBN reveals below-bandgap features whose energies depend on flake thickness and acceleration voltage and which are reproduced by retarded calculations of the direct electromagnetic interaction of the electron with a dielectric slab, without any defect contribution. When CLE is used to search for resonant excitation of TLS in thin samples, these features have to be taken into account, as they can easily be mistaken for defect signatures.
Ultimately, we aim at filtering the CLE signal stemming from the direct electromagnetic interaction from the CLE from resonant defect excitation. Of the filtering strategies considered, time gating is the most promising, since the former leads to quasi-instantaneous emission whereas emission from the latter is delayed by the excited-state lifetime; for the 4.1~eV defect, a coincidence time resolution of about 100~ps would retain roughly 90\% of the defect signal.

\begin{acknowledgments}
This work was supported by the European Union’s Horizon Europe research and innovation programme under grant agreements No. 101017720 (EBEAM) and No. 101094299 (IMPRESS). K.W. and T.T. acknowledge support from the CREST (JPMJCR24A5), JST and World Premier International Research Center Initiative (WPI), MEXT, Japan.

\textbf{Conflict of interest:} Author LHGT is an employee of Bruker AXS LLC, the manufacturer of the Nion HERMES by Bruker microscope used in this study. MK has financial interest in the Attolight M{\"o}nch CL collection system. All other authors declare no competing interests.

\textbf{AI use:} Generative AI (mainly Claude Opus 5, Sonnet 5, and Haiku 4.5 in Claude Code, and additionally ChatGPT 5.2-5.5) was used for coding the data analysis workflow and simulations, including the analytical solution of the electromagnetic boundary value problem.

\textbf{CRediT author-contribution statement:} Conceptualization: L. H. G. T., Y. A. and M. K. ; Methodology: A. M. F., Y. A., F. C., J.-D. B., F. H., U. H., M. K., L. H. G. T.; Software: Y. A., A. M. F., F. C.,  G. M.; Analysis: A. M. F.; Investigation: A. M. F., F. C., Y. A.; Resources: T.T. and K. W. ; Writing - Original Draft: A. M. F., M. K., L. H. G. T.; Writing - Review \& Editing: all authors;
\textbf{Data availability statement:}
The data presented in this work are openly available in the Zenodo repository at https://doi.org/10.5281/zenodo.24202400.
\end{acknowledgments}

\section{Supplementary Material}

In the same area where the CLE maps were taken, to visualize the emission, a CL map was taken at 60 kV acceleration voltage. 
The CL signal was coupled into a fiber bundle and led to a Princeton optical spectrometer where it was dispersed by a grating with a blaze wavelength of 300 nm and the signal was detected on a ProEM EMCCD camera with dwell time of 10 ms per pixel. 
As expected for carbon-doped hBN featuring a high density of 4.1 eV defects, CL emission was detected mainly at 4.1 eV with its phonon replicas.

\begin{figure}[ht]
    \centering
    \includegraphics[width=\linewidth]{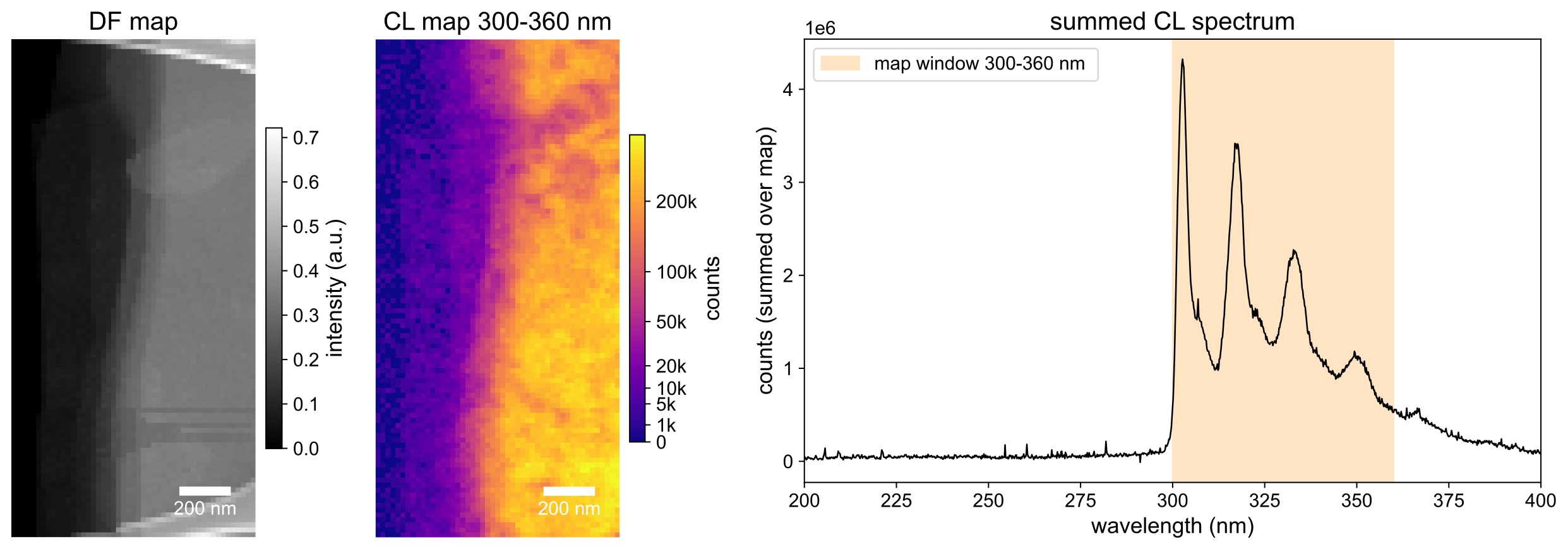}
    \caption{a) DF image acquired together with CL map at same area as CLE maps. b) CL map acquired in the same area as CLE maps from fig. \ref{fig:2_results}, filtered in energy range 300 nm - 360 nm, corresponding to emission from 4.1 eV defect including phonon replicas. c) Spectrum summed over full FOV of CL map, with energy window between 300 nm and 360 nm highlighted.}
    \label{fig:SI_CLmap}
\end{figure}

\begin{figure}[ht]
    \centering
    \includegraphics[width=\linewidth]{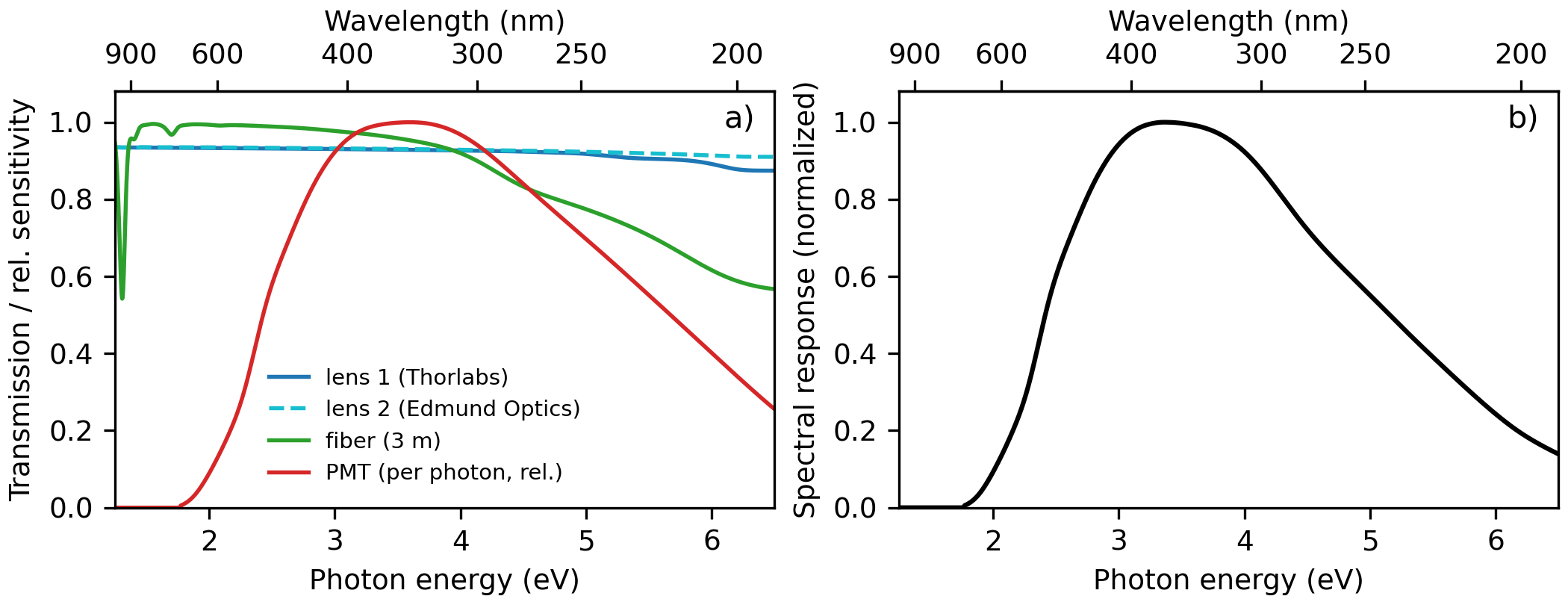}
    \caption{Spectral response of the light detection path used to correct the simulated spectra. a) Transmission of the two uncoated UV fused silica lenses (Thorlabs LA4936 and Edmund Optics 8919) and of the 3~m long Ceramoptec Optran UVNSS 600~$\mu$m fiber, and per-photon sensitivity of the Hamamatsu H10682-113 PMT normalized to its maximum, from manufacturer data.\cite{thorlabs2026LA4936, edmundoptics2026UVPCX8919, ceramoptec2026OptranUVNSS600, hamamatsu2025H10682113} b) Product of the four curves in a), normalized to its maximum. This curve was multiplied into the simulated CLE and CL spectra of Fig. \ref{fig:2_results}(c) and figure \ref{fig:SI_Yamamoto}. The top axes give the corresponding wavelength.}
    \label{fig:SI_response}
\end{figure}

The spectral response of the light detection path for CLE that was multiplied into the simulated spectra is shown in figure \ref{fig:SI_response}. It is the product of the transmission of the two uncoated UV fused silica lenses, the transmission of the optical fiber and the sensitivity of the PMT. For the lenses, we used the typical transmission curves provided by the manufacturers,\cite{thorlabs2026LA4936, edmundoptics2026UVPCX8919} which were measured not on the lenses themselves but on 10~mm and 3~mm thick samples of uncoated UV fused silica, respectively. The transmission of the fiber was taken from the attenuation curve provided by the manufacturer.\cite{ceramoptec2026OptranUVNSS600} The PMT sensitivity was digitized from the count sensitivity curve of the datasheet.\cite{hamamatsu2025H10682113} Since this curve is given per unit of incident optical power, we multiplied it by the photon energy to obtain a detection probability per photon. All curves were smoothed with a Gaussian filter (standard deviation of 3~nm for the lenses, 10~nm for the fiber and 20~nm for the PMT) to reduce noise, mainly from the digitization of the PMT curve. The resulting spectral response is normalized to its maximum, so it describes only the spectral shape and not the absolute detection efficiency. Its shape is dominated by the PMT. It has its maximum at 3.4~eV and drops to half of the maximum at 2.4~eV and at 5.2~eV.

\begin{figure}[ht]
    \centering
    \includegraphics[width=\linewidth]{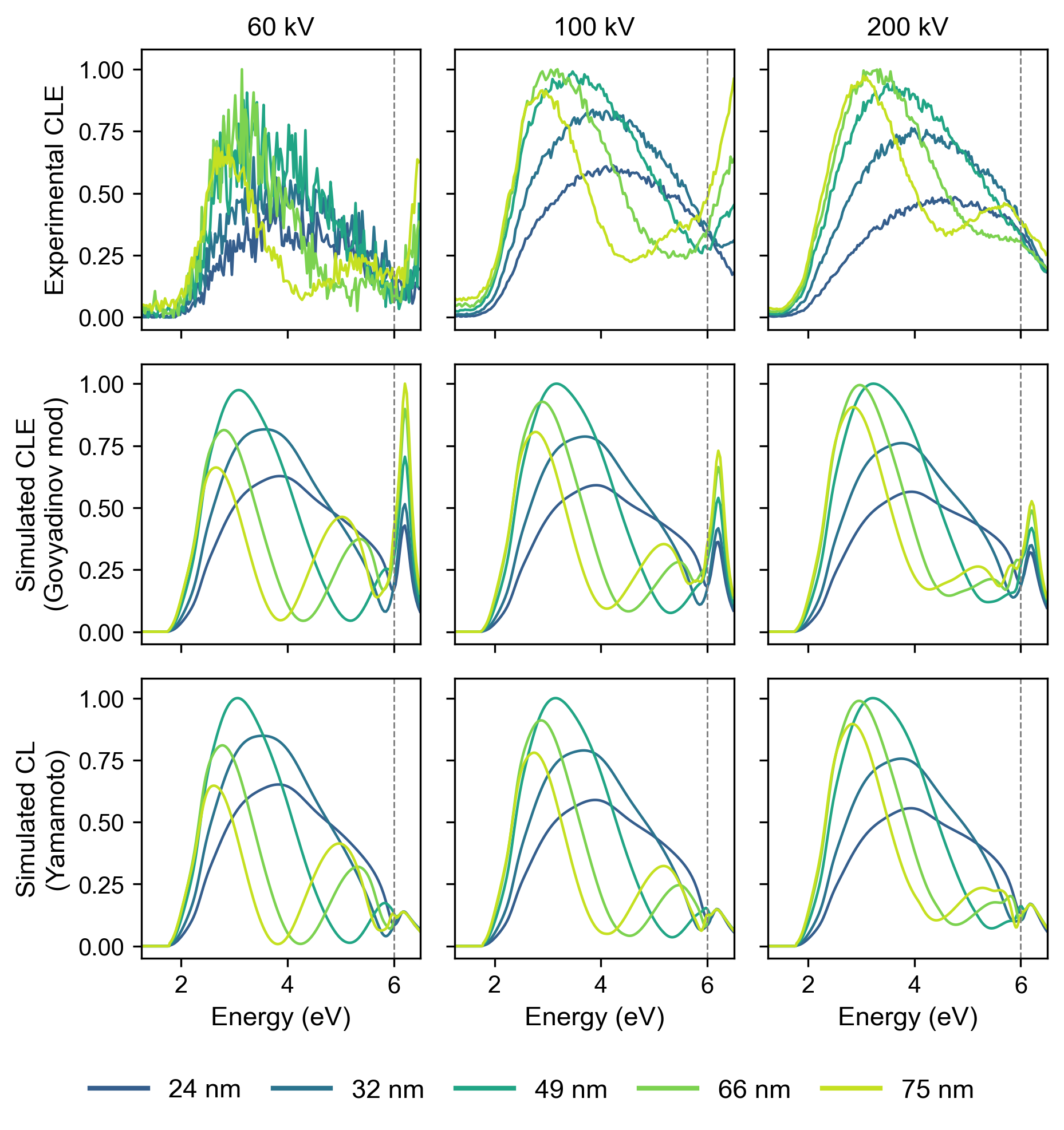}
    \caption{Experimental data and two different simulations: first row: experimental CLE spectra; second row: simulation of CLE spectra of fast electron passing an hBN slab, using framework based on Ref. \cite{govyadinovProbingLowenergyHyperbolic2017a}; bottom row: simulation of CL from a fast electron passing an hBN slab using the formalism of Ref. \cite{yamamotoCherenkovTransitionRadiation1996b}}
    \label{fig:SI_Yamamoto}
\end{figure}

In addition to the simulations using the framework of Govyadinov et al. \cite{govyadinovProbingLowenergyHyperbolic2017a}, we also performed simulations based on the simpler framework of Yamamoto et al. \cite{yamamotoCherenkovTransitionRadiation1996b}.
Both simulations solve the same boundary-value problem of a moving charge passing through a dielectric slab and add all the fields which are reflected or transmitted at the two surfaces and both only take into account the backward fraction of the emission in the end. The fundamental difference is that the quantity calculated by the Yamamoto framework is the emitted light, while the Govyadinov framework calculates the energy loss, and then we select the radiative part of this loss. For the direct electromagnetic interaction we specifically expect no difference between the two quantities, because electron energy loss directly leads to photon emission at the same energy. While the Yamamoto framework does not take into account anisotropy of the material's dielectric function, anisotropy is intrinsically taken into account by the Govyadinov framework. 
Figure \ref{fig:SI_Yamamoto} shows in its first and second rows the experimental CLE spectra and the results from the Govyadinov CLE simulations as were shown in the main text, and in its bottom row the Yamamoto CL simulation. The two different simulations give almost identical results, especially below the band gap. We thus conclude that the anisotropy of hBN as well as absorption in the slab have little influence in our case. Above the bandgap the Govyadinov framework produces higher intensities than the Yamamoto model. This is because while in the Yamamoto model absorption of the light in the slab is taken into account, it is not by our extraction of the radiative part of EELS in our adaptation of the Govyadinov framework.

\begin{figure}[ht]
    \centering
    \includegraphics[width=0.9\linewidth]{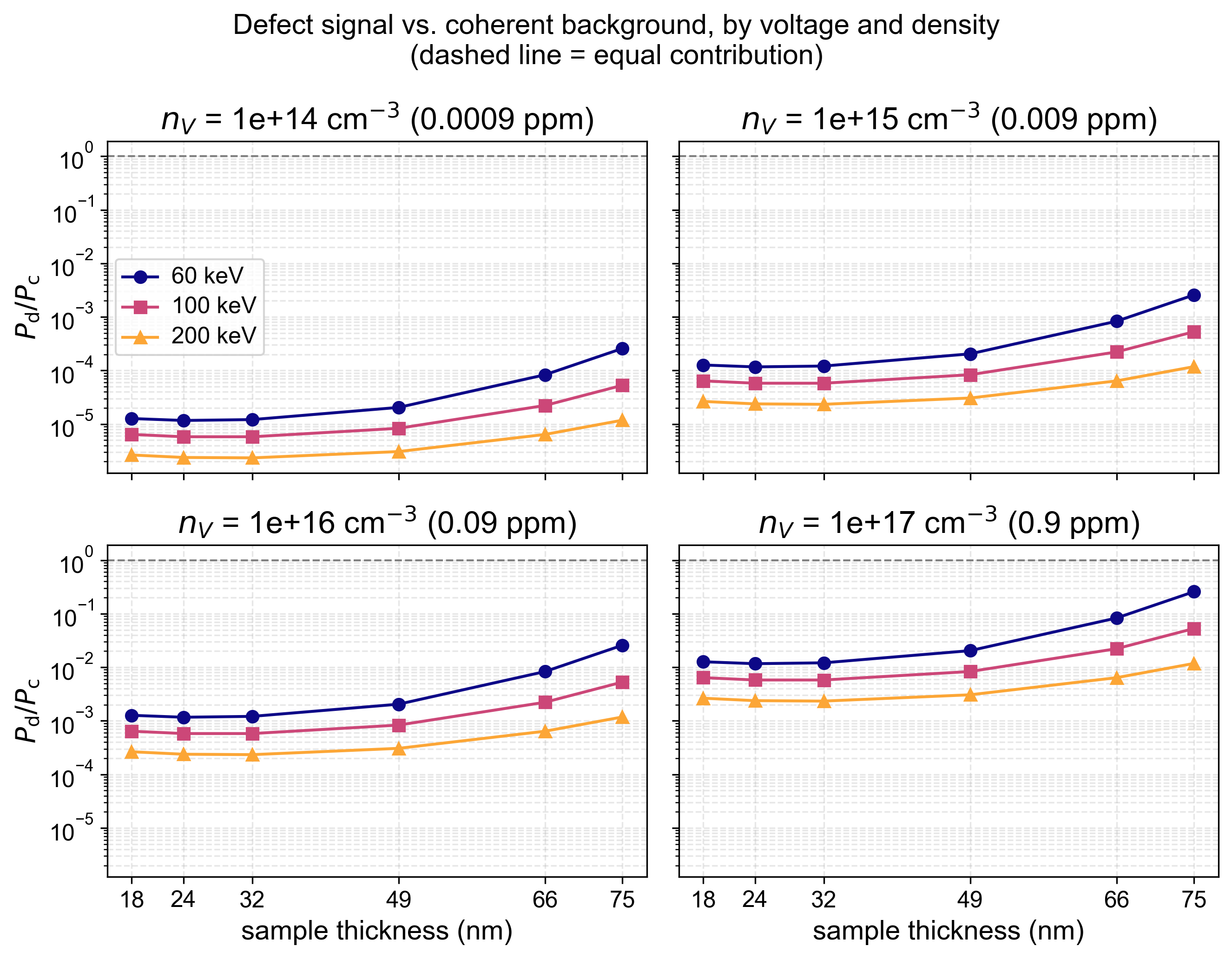}
    \caption{Ratios of the probabilities of resonant defect excitation versus direct electromagnetic interaction depending on sample thickness (x-axes), voltage (differently colored curves), and defect density (different subplots). Depending on those parameters the resulting values of the ratio span several orders of magnitude.}
    \label{fig:SI_prob_ratios}
\end{figure}

The relative intensity of the defect excitation versus emission from the direct electromagnetic interaction was roughly estimated by computing two independent per-electron probabilities in the following manner. The coherent-response probability was obtained by spectrally integrating the direct electromagnetic interaction simulated with the framework described above over an energy window between 3.44 and 4.13 eV, which corresponds approximately to the width of the defect emission with its phonon replicas, as measured in CL.
The probability of resonant defect excitation was modeled in the dipole near-field limit following \cite{garciadeabajoOpticalExcitationsElectron2010}, assuming a defect lifetime of 1.1 ns \cite{museur2008DefectrelatedPhotoluminescenceHexagonal} and a radiative efficiency of unity.
 Since the radiative quantum efficiency of the 4.1~eV center has not been measured, we set it to unity, which is an upper bound; first-principles calculations for the C$_\mathrm{B}$C$_\mathrm{N}$ dimer support a value close to one, since they give an intersystem-crossing rate far below the radiative rate and a radiative lifetime of 1.2~ns,\cite{mackoit-sinkeviciene2019CarbonDimerDefect} close to the measured 1.1~ns.\cite{museur2008DefectrelatedPhotoluminescenceHexagonal, eraFastLuminescenceCarbonrelated1981}
Also, no reliable experimental value for the density of the 4.1~eV emitters in this material has been reported. To compare the relative intensity of the signals from defect excitation and direct electromagnetic interaction when scanning a carbon-doped hBN flake of the type used in our experiment \cite{taniguchiSynthesisHighpurityBoron2007, onoderaCarbonAnnealedHPHThexagonal2020}, a defect density between $n_{\mathrm{def}}=10^{14}~\mathrm{cm}^{-3}$ and $n_{\mathrm{def}}=10^{17}~\mathrm{cm}^{-3}$ is assumed. The assumed value should be regarded as an estimate of order-of-magnitude rather than a measured material parameter; chosen within the concentration range that was reported for the NV centers in diamond \cite{liReviewStudyDiamond2025} and well below the carbon concentration of $10^{18}$--$10^{20}~\mathrm{cm}^{-3}$ reported for this material.~\cite{onoderaCarbonAnnealedHPHThexagonal2020}
As shown in fig. \ref{fig:SI_prob_ratios} the resulting ratio between the probability of resonant defect excitation and the probability of direct electromagnetic interaction is highly dependent on the number of defects per sample area (and thus on the defect density and the sample thickness) and also on acceleration voltage.

\end{document}